\documentclass{article}
\usepackage[T1]{fontenc}
\usepackage{graphicx}
\usepackage{amsmath}
\usepackage{booktabs}
\usepackage{microtype}
\usepackage[margin=1.0in]{geometry}
\usepackage[backend=biber,style=numeric]{biblatex}
\usepackage{hyperref}
\usepackage{authblk}

\title{Bayesian Nonparametric Modeling of Solid Cancer Mortality Among Atomic Bomb Survivors}

\author{A.~M.~Decker}
\author{R.~S.~Kemp}
\affil{Department of Nuclear Science and Engineering,
        Massachusetts Institute of Technology}

\begin{document}
\maketitle

\begin{abstract}
Using data from the Life Span Study (1950--2003) of survivors of the atomic bombings of Hiroshima and Nagasaki, we revisit the linear no-threshold model of the excess relative risk of solid cancer death from radiation exposure using a range of parametric and nonparametric Bayesian Markov chain Monte Carlo techniques. Specifically, we evaluate flexible dose-response relationships and flexible effect-modifier relationships using Bayesian Additive Regression Trees and compare our results with the functional forms used by Ozasa et al.\ in the Life Span Study's Report 14. A linear dose response with nonparametric effect modifiers is the best-performing model based on out-of-sample predictive performance in a 20-fold cross-validation scheme and as measured by the PSIS-LOO metric, though it is only a small improvement with high uncertainty. These results are consistent with the use of a linear dose response for radiation protection standards and demonstrate the possibility of better predicting how individual-level characteristics like age at exposure and attained age affect health outcomes. The code used to produce these analyses is available at \href{https://github.com/amdecker/dose-response-modeling}{https://github.com/amdecker/dose-response-modeling}.
\end{abstract}

\section{Introduction}
When our goal is to discover the relationship between the risk of dying from cancer, the dose of radiation received, and individual characteristics like age at exposure, attained age, and sex, we should make as few assumptions about the shapes of these relationships as possible. Our understanding of biology may favor some models, but epidemiological data contain information about all biological mechanisms, both known and unknown. Regardless of whether the data suggest a linear, threshold, sublinear, supralinear, or more convoluted relationship, our predictive model should adjust accordingly, provided there are adequate data.

The Life Span Study (LSS), the largest publicly available dataset on radiation effects at low doses, records the cause of death of 86,611 survivors of the atomic bombings of Hiroshima and Nagasaki from 1950 to 2003. The average dose received, measured as the DS02 weighted colon dose~\autocite{young_executive_2005}, was 117~mGy, and 73\% of people received a low dose, below 50~mGy. Of the 50,620 deaths recorded as of 2003, 22\% were caused by a solid cancer in organs or tissues. To estimate the excess relative risk of solid cancer death caused by a particular radiation dose, \textcite{ozasa_studies_2012} assume that the relationship between radiation dose and excess relative risk is one of a small number of specific polynomial forms with parametric effect modifiers, as discussed in Section~\ref{section:lss-methods}. Interpretable polynomials may be useful for making radiation protection policy, but they presuppose answers to the more fundamental questions about the shape of the dose response and the varying susceptibilities of subpopulations, also known as effect heterogeneity.

\begin{figure}[h!]
    \centering
    \includegraphics[width=0.8\linewidth]{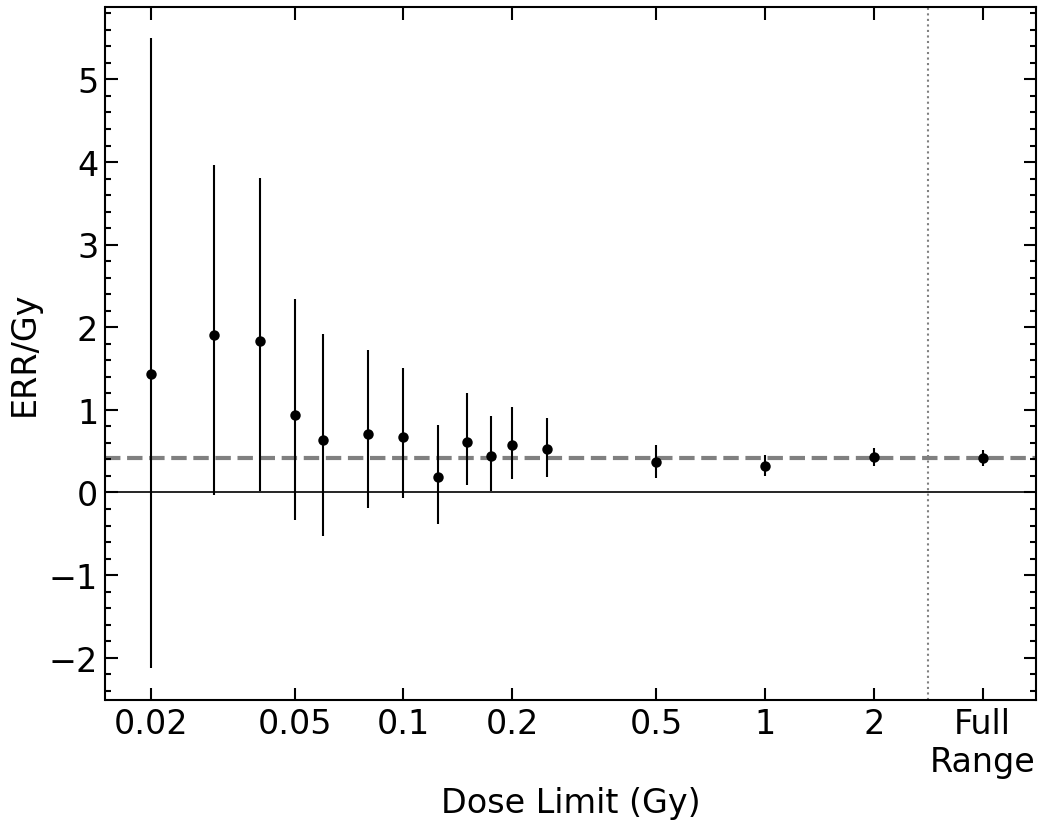}
    \caption{Our reproduction of Figure 5 of \textcite{ozasa_studies_2012}: the excess relative risk per gray (ERR/Gy) for doses below each dose limit. Each point is a separate piecewise linear fit of our Bayesian linear model with parametric effect modifiers, with one slope below the dose limit and another above it, and with the effect modifiers shared between the two dose ranges. Points are posterior means and error bars are 95\% credible intervals. The rightmost point and the dashed line are the linear fit over the full dose range.}
    \label{fig:err-gy}
\end{figure}

Advances in Bayesian machine learning enable us to model flexible relationships for the dose response and heterogeneous effects while quantifying uncertainty. These methods make few assumptions about the form of the model, which allows for the discovery of better effect prediction models. We use Bayesian Additive Regression Trees (BART) and a $K$-fold cross-validation scheme and the Pareto-smoothed importance sampling leave-one-out cross-validation metric (PSIS-LOO) to estimate out-of-sample predictive performance. We find that the best-performing model combines a linear dose response with nonlinear BART effect modifiers. Additional flexibility in the dose response does not lead to better predictive performance, indicating the apparent increase in excess risk per unit dose at low doses seen in the epidemiological data~\autocite{ozasa_studies_2012, richardson_cancer_2023} (Figure~\ref{fig:err-gy} reproduces it for the LSS) may be an artifact of a linear model and noisy, low-dose data, rather than an indication a model with low-dose nonlinearities is likely.

\section{Methods}
\subsection{Review of Life Span Study Methods} \label{section:lss-methods}
\textcite{ozasa_studies_2012} model the excess relative risk of solid cancer as a parametric function of dose. The relative risk at a particular dose is the number of cancer deaths, $y$, per person-year at risk, $p$, at that dose, divided by the baseline rate of cancer deaths, $\lambda_0$:
\begin{equation}
    \text{RR} = \frac{y / p}{\lambda_0}.
\end{equation}

The excess relative risk is
\begin{equation}
    \text{ERR} = \text{RR} - 1.
\end{equation}
If the relative risk is one, then there is no difference between the cancer rate at the dose of interest and the baseline rate, so the excess relative risk is zero.

Ozasa et al.\ use Poisson regression to model the number of deaths due to solid cancer. For a group $i$ of people with similar characteristics (age at exposure, attained age, sex, city), the total expected number of solid cancer deaths $\hat y_i$ across the full study period is a function of the baseline rate $\lambda_0$, the excess relative risk, and the number of person-years $p_i$ in the group:
\begin{equation}
    \hat y_i = \lambda_0(c, s, e, a)[1 + \text{ERR}(d, s, e, a)]p_i.  \label{eq:y_i}
\end{equation}

The baseline rate, $\lambda_0$, controls for potential observed confounders and extraneous variables, such as the city (Hiroshima or Nagasaki) $c$, sex $s$, age at the time of exposure $e$, and attained age $a$. Controlling for these variables means that differences in the excess relative risk can be attributed to differences in the radiation dose received, under the assumption that there is no unmeasured confounder, like smoking habits or occupation, that is not equally distributed among the baseline and exposed populations. In our models, as in background-stratified Poisson regression~\autocite{richardson_background_2012}, each stratum of city, sex, age at exposure category, and attained age category has its own baseline rate, which is integrated out of the likelihood rather than estimated, so the baseline needs no parametric form. Appendix~\ref{section:likelihood-derivation} details how the baseline rate is analytically accounted for under the Poisson regression model.

The survivors received an acute dose in 1945, and follow-up began in 1950. This means the analysis estimates cancer mortality only among five-year survivors and does not characterize earlier mortality, if any was present, during the unobserved period. The INWORKS analysis of radiation workers~\autocite{richardson_cancer_2023}, by contrast, is a lagged-exposure model that  assumes the effects of occupational exposures are lagged by ten years. Effect heterogeneity allows the excess relative risk to vary across time based on one's age at exposure and current attained age, but deaths from other causes are censored: someone who dies prematurely in an automobile accident, for example, might have died later of cancer, even though we do not see this in the data. The model therefore considers only the excess risk of cancer mortality beyond a baseline cancer risk among those who survive other causes of death.

Classically, the excess relative risk is a parametric function of the radiation dose, denoted $f(d)$, that must be assumed before analysis. Heterogeneous effects, $\varepsilon(s, e, a)$, are modeled parametrically based on sex, age at exposure, and attained age to allow groups with different characteristics to have different sensitivities to the same dose of radiation:
\begin{equation}
    \text{ERR} = f(d) \, \varepsilon(s, e, a). \label{eq:err-f-eps}
\end{equation}

Ozasa et al.\ consider a limited number of dose-response shapes. Among the models considered are linear, linear-quadratic, and quadratic:
\begin{align}
f(d) &= \beta d && \text{Linear} \label{eq:linear-dose-response} \\
f(d) &= \beta_0 d + \beta_1 d^2 && \text{Linear-quadratic} \\
f(d) &= \beta d^2 && \text{Quadratic}
\end{align}

There are no intercept parameters because at zero Gy the excess relative risk is zero: the baseline group cannot have an excess risk relative to itself.

The parametric effect modification used by Ozasa et al.\ is
\begin{equation}
    \varepsilon(s, e, a) = \exp\bigl(\tau (e - 30) + \nu \log(a / 70)\bigr)(1 + \sigma s).  \label{eq:parametric-effect-mod}
\end{equation}

By convention, the reference person is exposed at age 30 and has attained age 70~\autocite{preston_studies_2003}. The parameter $\tau$ represents the modification due to an age at exposure different from 30, $\nu$ the modification due to an attained age different from 70, and $\sigma$ the modification due to sex. Sex is coded as $1$ for female and $-1$ for male, so $\beta$ is the sex-averaged excess relative risk per gray at the reference ages.

\subsection{Nonparametric Bayesian Methods} \label{section:bayesian-methods}
Assuming fixed functional forms for the dose response and the effect modification sets extremely strong priors on what we expect the shape of the data to be. In addition to freeing ourselves from the stricture of an assumed model, there are empirical observations that motivate a more flexible model. \textcite{ozasa_studies_2012} and the INWORKS cohort study of radiation workers~\autocite{richardson_cancer_2023} report that when a linear model is fit to successively lower dose ranges, the ERR/Gy stays roughly constant, then increases. The traditional polynomial models are not designed to capture this trend because of their rigid functional forms. 

Advances in Bayesian machine learning such as BART allow for flexible, nonparametric modeling while maintaining robust uncertainty quantification~\autocite{chipman_bart_2010}. BART is a sum-of-trees method that often outperforms neural networks, random forests, and boosted trees on various regression tasks with little hyperparameter tuning and little overfitting~\autocite{chipman_bart_2010}. It is flexible enough to identify dose-response and effect-modification relationships without assumptions that constrain their shapes. It also provides uncertainty quantification in the form of posterior distributions of predictions and learned tree structures. As shown in Eq.~\eqref{eq:varying-coef-bart}, we can use it as a drop-in replacement for the dose-response parameter and effect modifier parameters in the relative risk model or, as shown in Eq.~\eqref{eq:bart-effect-mod}, only as a replacement for the effect modifier $\varepsilon$. A fitted BART model consists of $m$ binary trees for each of the posterior draws kept after warm-up. To obtain the predicted value for a given input from a single draw, one uses the sampled decision rules to trace down each of the $m$ trees and sums the values of the terminal nodes reached. To obtain a point estimate, like the mean value for a given input, one averages over all draws.

For all of our models we use four chains, each with 1,000 warm-up (tuning) iterations that are discarded and 2,500 draws that are kept. Across all chains, we obtain 10,000 posterior draws. BART models use 200 trees, and a prior probability of a node splitting at depth $d$ is $\alpha(1 + d)^{-\beta}$ where we follow the suggestion of \textcite{chipman_bart_2010} and use $\alpha=0.95$, $\beta=2$.

We examined standard Markov chain Monte Carlo (MCMC) sampling diagnostics to check that the sampler had converged: $\hat R$, which compares the variance between chains with the variance within them; the effective sample size; and the number of divergences~\autocite{vehtari_rank-normalization_2021}. The fully parametric models converged well, with $\hat R \approx 1.00$, effective sample sizes above 5,000, and no divergences. Some of the BART models, especially the Quadratic model with BART effect modifier, had a harder time converging: their trees mix slowly, and the effective sample sizes of their dose coefficients are much smaller than those of the parametric models. Their posteriors, and the intervals reported for them, should therefore be regarded as approximate.

The Bayesian MCMC models have the same form as Eq.~\eqref{eq:y_i}, but instead of using only fixed, parametric forms for the dose response and effect modifications, we also use flexible BART models. 

Our varying-coefficient BART model describes the excess relative risk per Gy as a function $g$ of dose, sex, age at exposure, and attained age:
\begin{equation}
    \text{ERR} = g(d, s, e, a) d, \qquad g = \text{BART}. \label{eq:varying-coef-bart}
\end{equation}

While $g$ could represent the excess relative risk instead of the excess relative risk per Gy, it would result in inflated posterior uncertainty. Since the likelihood depends on the relative risks only through their ratios within each stratum (Appendix~\ref{section:likelihood-derivation}), multiplying every relative risk in a stratum by the same constant leaves the likelihood unchanged because the constant is absorbed by the stratum's baseline rate. Unlike the parametric models, whose relative risk is one at zero dose by construction, a pure BART model of excess relative risk would not be constrained to have an intercept $g(0, s, e, a) = 0$, so one would be forced to have each prediction of the ERR be $g(d, s, e, a) - g(0, s, e, a)$, and all the uncertainty of low-dose predictions would therefore be carried through to all dose levels.  

Instead, letting $g$ represent the ERR/Gy and multiplying by the dose ensures the excess relative risk is zero at zero dose by construction, and each dose level carries the appropriate level of posterior uncertainty.

We also combine parametric dose-response models, $f(d)$, with a BART effect modifier, modeling the log effect modifier with BART:
\begin{equation}
    \text{ERR} = f(d) \, \frac{\exp\bigl(h(s, e, a)\bigr)}{\varepsilon_{\text{ref}}}, \qquad h = \text{BART}, \label{eq:bart-effect-mod}
\end{equation}
where $\varepsilon_{\text{ref}} = \tfrac{1}{2}\bigl[\exp h(-1, 30, 70) + \exp h(1, 30, 70)\bigr]$ is the sex-averaged BART effect modifier for a person exposed at age 30 at attained age 70. Dividing by it makes the effect modifier average one over sex at these reference ages, as the parametric effect modifier of Eq.~\eqref{eq:parametric-effect-mod} does, so the dose coefficients have the same meaning in both kinds of model. For example, the Linear BART model, which uses BART only for the effect modifiers, is
\begin{equation}
    \text{ERR} = \beta d \, \frac{\exp\bigl(h(s, e, a)\bigr)}{\varepsilon_{\text{ref}}}.
\end{equation}

Comparing the predictive performance of the varying-coefficient BART model (Eq.~\eqref{eq:varying-coef-bart}) with that of models that have a fixed dose response allows us to determine the best data-informed dose-response shape among our models.

Where the dose response is fixed as linear, linear-quadratic, or quadratic, comparing the models using parametric effect modifiers (Eq.~\eqref{eq:parametric-effect-mod}) with those using BART (Eq.~\eqref{eq:bart-effect-mod}) allows us to determine the best model for predicting heterogeneous effects.

The dose coefficients and $\nu$ have weakly informative $\text{Normal}(0, 10)$ priors (mean 0, standard deviation 10), as does $\tau$ per decade of age at exposure. The sex modifier $\sigma$ has a $\text{Uniform}(-1, 1)$ prior so that, in the most extreme case, the dose response is either zero or doubled due to sex, because Ozasa et al.\ code male as $-1$ and female as $1$. In practice, the parameters are further bounded: we prevent sampling of parameters that would result in a negative relative risk, so the excess relative risk can never be less than $-1$. Note that this modeling framework permits the possibility of hormesis---the conjecture that some radiation is beneficial.

All non-BART models were created using NumPyro~\autocite{bingham_pyro_2019, phan_composable_2019}. BART models were created using PyMC and PyMC-BART~\autocite{abril-pla_pymc_2023, quiroga_bayesian_2023}.

\subsection{Model Comparison}
Because the likelihood is defined per stratum (Appendix~\ref{section:likelihood-derivation}), the natural unit of out-of-sample prediction is a stratum: given a held-out stratum's total number of solid cancer deaths, a model predicts how those deaths are divided among the stratum's rows, which differ in dose and the other covariates. An ideal comparison would be leave-one-stratum-out cross-validation, but computationally this is prohibitively expensive because it involves repeatedly training a model on all but one stratum and testing on the remaining stratum until all strata have been tested. Pareto-smoothed importance sampling leave-one-out cross-validation (PSIS-LOO) and $K$-fold cross-validation are two common alternatives, and we compare our models using both metrics~\autocite{vehtari_pareto_2024}. Training and testing a model on the same set of data is like giving a student the final exam as a study guide. Unlike a traditional train-test split, cross-validation allows all the data to be used for both training and evaluation. The 631 strata are randomly assigned to 20 folds; for each fold, the model is trained on the strata in the other 19 folds (95\% of the strata), and the deviance is calculated for the held-out strata. The predictive deviance per stratum, for the $n = 537$ strata with at least one solid cancer death, $S$ posterior draws $\theta_s$, and $\mathbf{y}_i$ the vector of solid cancer deaths in the rows of stratum $i$, is
\begin{equation}
    -\frac{2}{n} \sum_{i=1}^n \log \frac{1}{S} \sum_{s=1}^S p(\mathbf{y}_i \mid \theta_s),
\end{equation}
where $p(\mathbf{y}_i \mid \theta_s)$ is the stratified likelihood of how stratum $i$'s deaths are divided among its rows, defined in Appendix~\ref{section:likelihood-derivation}. Since the likelihood depends only on how the deaths within a stratum are distributed, strata with no deaths do not contribute to the likelihood calculation. Each stratum's deviance is computed from the fold in which it was held out, and the per-stratum deviances are pooled across folds.

A lower deviance indicates that the model better predicts data it has not seen before, increasing our confidence that it has captured the general trend rather than overfitting to noise.

\section{Results} \label{section:results}
\begin{figure}[tbp]
    \centering
    \includegraphics[width=0.8\linewidth]{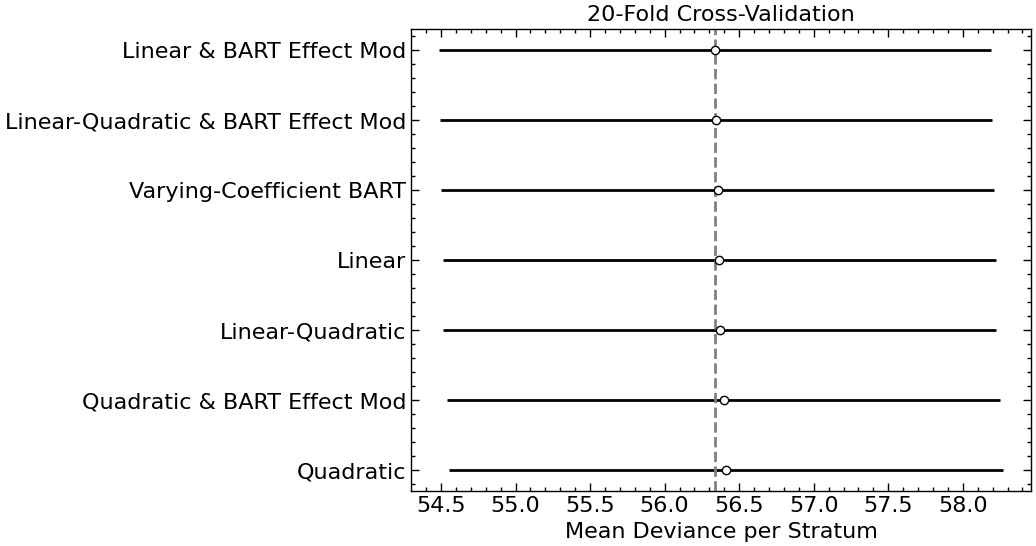}
    \includegraphics[width=0.8\linewidth]{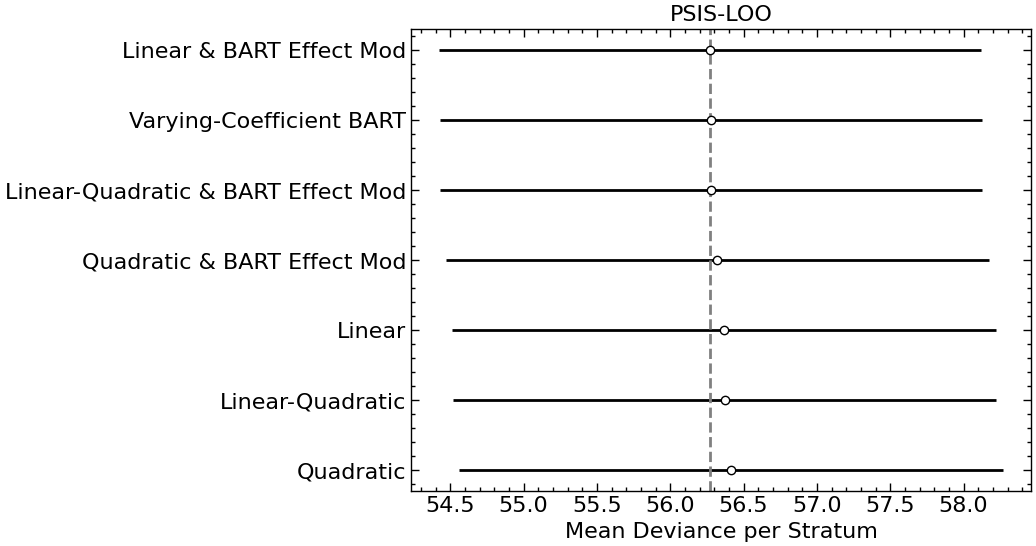}
    \caption{The linear dose-response model with nonparametric BART effect modifiers is the best-performing model on the PSIS-LOO metric and in our 20-fold cross-validation. The mean predictive deviance per held-out stratum, pooled across folds, is plotted on the abscissa, with models on the ordinate. Error bars are the standard error of the mean across the 537 strata with deaths; they reflect how much the strata differ in how hard they are to predict, and are much larger than the stratum-by-stratum differences between models. The dashed line marks the best predictive performance, and models are ordered from best (top) to worst (bottom).}
    \label{fig:cv}
\end{figure}

We found that using the flexible varying-coefficient BART does not improve out-of-sample predictive performance relative to a linear dose-response term, but using BART for the effect modifiers does improve performance compared with the standard parametric models, as shown in Figure~\ref{fig:cv}. The linear dose response with BART effect modifiers has the lowest cross-validated deviance and the lowest PSIS-LOO deviance estimate, indicating it is the best performing model out of the set of models compared.

The differences between models are small: relative to the Linear model with BART modifiers, the average stratum-by-stratum difference in deviance is $0.004 \pm 0.003$ for the Linear-Quadratic BART model, $0.015 \pm 0.013$ for the varying-coefficient model, $0.027 \pm 0.017$ for the parametric linear model, $0.029 \pm 0.018$ for the parametric linear-quadratic model, $0.056 \pm 0.024$ for the Quadratic BART model, and $0.071 \pm 0.029$ for the parametric quadratic model. PSIS-LOO also ranks the linear model with BART effect modifiers first, ahead of the varying-coefficient model by $0.006 \pm 0.013$ and the parametric linear model by $0.094 \pm 0.019$ per stratum. 

These results are consistent with a linear dose response over the 0--3~Gy range, but the linear-quadratic dose response performs almost identically. The better performance of the BART effect modifiers suggests that further improvements can be made to our understanding of how susceptible different subpopulations may be to solid cancer mortality when exposed to ionizing radiation. These results do not preclude the possibility that a better dose-response model exists, but, given these data, it is not among the models considered here.

\begin{figure}[tbp]
    \centering
    \includegraphics[width=0.8\linewidth]{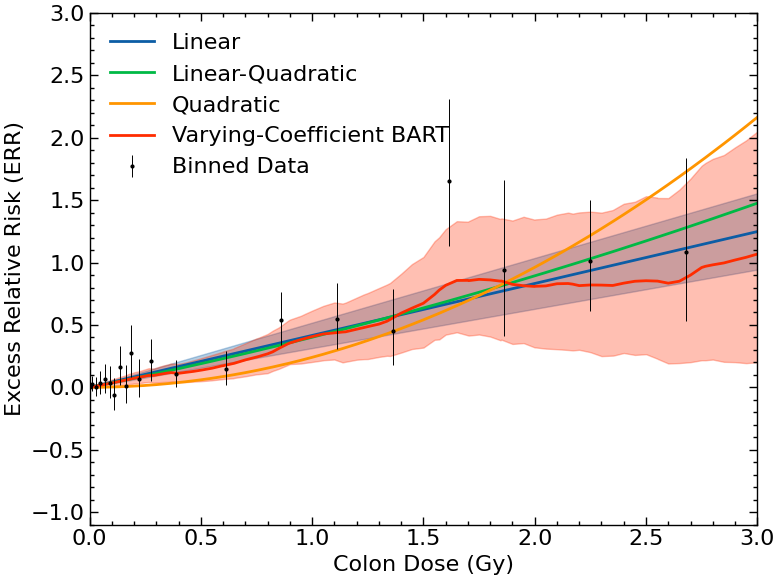}
    \caption{Excess relative risk by dose with 95\% credible intervals shown only for the linear and varying-coefficient BART models. The non-BART models are fully parametric, including the effect modification. All model curves are the excess relative risk for the reference sex-averaged person exposed at age 30 at attained age 70. The black points are excess relative risks for each dose category, relative to the 0--5~mGy category, with 95\% confidence intervals.}
    \label{fig:bayesian-dose-response}
\end{figure}

The mean predictions of the varying-coefficient BART model deviate from linearity at high doses, as shown in Figure~\ref{fig:bayesian-dose-response}. All the model curves in Figure~\ref{fig:bayesian-dose-response} are displayed for the reference sex-averaged person exposed at age 30 who lives until 70. For the varying-coefficient BART model, this shows how the excess relative risk changes as we change dose while holding the other covariates constant at their reference values. There is sublinear behavior near 0.5 Gy, supralinear behavior between 1.5 and 1.9 Gy, and tapering with large posterior uncertainty beyond 2.0 Gy indicating a lack of support for any particular dose-response relationship. There are no deviations from linearity in the low dose region below 100 mGy, indicating the increasing ERR/Gy at low doses seen in Figure \ref{fig:err-gy} may be an artifact of linear fits to noisy data at very low doses. 

\begin{table}[tbp]
    \centering
    \caption{Linear model parameter estimates with 95\% confidence or credible intervals. Ozasa et al.\ report confidence intervals; the Bayesian approaches report credible intervals. ``Bayesian (parametric)'' is our Bayesian model with the parametric effect modifiers of Eq.~\eqref{eq:parametric-effect-mod}. Dashes in the Ozasa et al.\ row indicate values not reported; dashes in the BART row indicate parameters that the model does not have, because BART does not learn single parameters for each of the effect modification variables. See Figure~\ref{fig:partial-dependence} for a partial dependence comparison of effect modifiers. The parameters $\sigma$, $\tau$, and $\nu$ are the modifiers for sex, age at exposure (per year), and attained age, respectively.}
    \label{tab:linear-param}
    \begin{tabular}{lcccc}
        \toprule
        \textbf{Method} & \multicolumn{4}{c}{\textbf{Linear Model Parameters}} \\
        \cmidrule(l){2-5}
        & \shortstack{$\beta$ \\ (dose response)} & \shortstack{$\sigma$ \\ (sex)} & \shortstack{$\tau$ \\ (age at exposure)} & \shortstack{$\nu$ \\ (attained age)} \\
        \midrule
        Ozasa et al. & $0.42$ & $0.34$ & $-0.035$ & $-0.86$ \\
        & $(0.32, 0.53)$ & -- & -- & $(-1.60, -0.06)$ \\
        \midrule
        Bayesian (parametric) & $0.42$ & $0.34$ & $-0.036$ & $-0.82$ \\
        & $(0.32, 0.52)$ & $(0.17, 0.50)$ & $(-0.05, -0.02)$ & $(-1.64, -0.05)$ \\
        \midrule
        With BART Effect Modifiers & $0.44$ & -- & -- & -- \\
        & $(0.18, 0.75)$ & -- & -- & -- \\
        \bottomrule
    \end{tabular}
\end{table}

\begin{table}[tbp]
    \centering
    \caption{Linear-quadratic model parameter estimates with 95\% credible intervals. Dashes as in Table~\ref{tab:linear-param}. The parameters $\sigma$, $\tau$, and $\nu$ are the modifiers for sex, age at exposure (per year), and attained age, respectively.}
    \label{tab:linear-quadratic}
    \begin{tabular}{lccccc}
        \toprule
        \textbf{Method} & \multicolumn{5}{c}{\textbf{Linear-Quadratic Model Parameters}} \\
        \cmidrule(l){2-6}
        & \shortstack{$\beta_0$ \\ (linear)} & \shortstack{$\beta_1$ \\ (quadratic)} & \shortstack{$\sigma$ \\ (sex)} & \shortstack{$\tau$ \\ (age at exposure)} & \shortstack{$\nu$ \\ (attained age)} \\
        \midrule
        Ozasa et al. & $0.36$ & $0.038$ & $0.35$ & $-0.034$ & $-0.86$ \\
        & -- & -- & -- & -- & -- \\
        \midrule
        Bayesian (parametric) & $0.36$ & $0.045$ & $0.36$ & $-0.035$ & $-0.80$ \\
        & $(0.19, 0.52)$ & $(-0.04, 0.14)$ & $(0.19, 0.53)$ & $(-0.05, -0.02)$ & $(-1.56, -0.02)$ \\
        \midrule
        With BART Effect Modifiers & $0.48$ & $0.037$ & -- & -- & -- \\
        & $(0.17, 0.83)$ & $(-0.07, 0.15)$ & -- & -- & -- \\
        \bottomrule
    \end{tabular}
\end{table}

\begin{table}[tbp]
    \centering
    \caption{Quadratic model parameter estimates with 95\% credible intervals. Dashes as in Table~\ref{tab:linear-param}. The parameters $\sigma$, $\tau$, and $\nu$ are the modifiers for sex, age at exposure (per year), and attained age, respectively.}
    \label{tab:quadratic}
    \begin{tabular}{lcccc}
        \toprule
        \textbf{Method} & \multicolumn{4}{c}{\textbf{Quadratic Model Parameters}} \\
        \cmidrule(l){2-5}
        & \shortstack{$\beta$ \\ (quadratic)} & \shortstack{$\sigma$ \\ (sex)} & \shortstack{$\tau$ \\ (age at exposure)} & \shortstack{$\nu$ \\ (attained age)} \\
        \midrule
        Ozasa et al. & $0.22$ & $0.40$ & $-0.035$ & $-0.86$ \\
        & -- & -- & -- & -- \\
        \midrule
        Bayesian (parametric) & $0.24$ & $0.40$ & $-0.036$ & $-0.85$ \\
        & $(0.17, 0.31)$ & $(0.21, 0.57)$ & $(-0.05, -0.02)$ & $(-1.69, 0.14)$ \\
        \midrule
        With BART Effect Modifiers & $0.24$ & -- & -- & -- \\
        & $(0.08, 0.42)$ & -- & -- & -- \\
        \bottomrule
    \end{tabular}
\end{table}

Tables~\ref{tab:linear-param}--\ref{tab:quadratic} show agreement between the results of Ozasa et al.\ and the parametric Bayesian MCMC methods discussed in Section~\ref{section:bayesian-methods}. The effect modifiers of the Linear, Linear-Quadratic, and Quadratic BART models are not reported in the tables because they do not assume a specific functional form. The dose coefficients of the BART models have credible intervals roughly two to three times wider than those of the parametric models because the anchoring in Eq.~\eqref{eq:bart-effect-mod} makes the effect modifier uncertainty dependent on the uncertainty at a specific covariate profile.

\begin{figure}[tbp]
    \centering
    \includegraphics[width=0.82\linewidth]{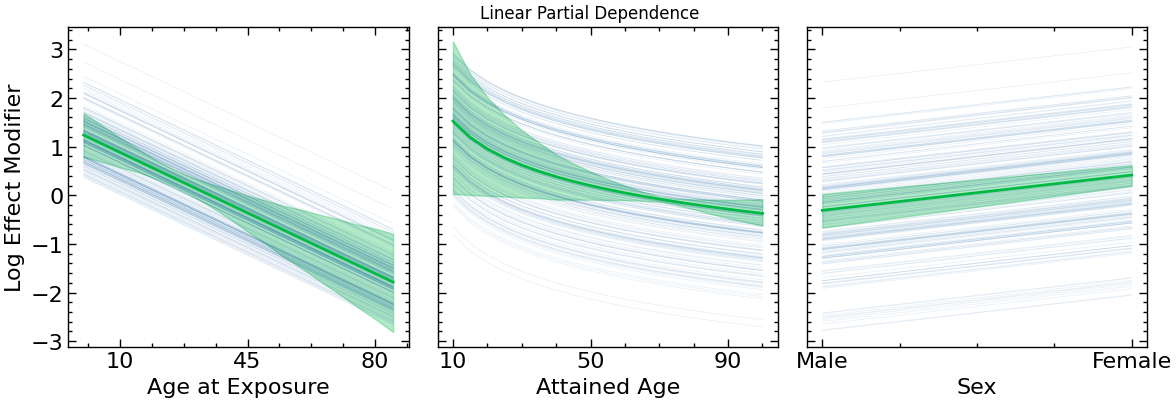}
    \includegraphics[width=0.82\linewidth]{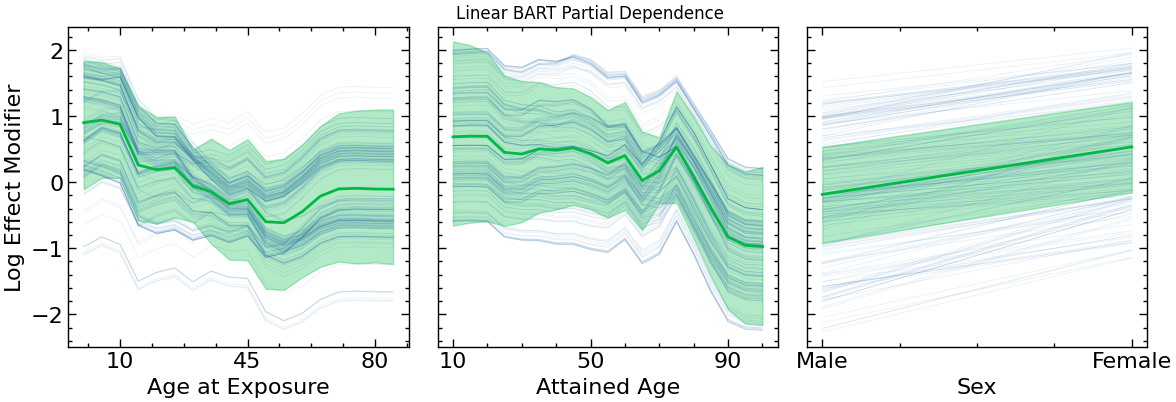}
    \includegraphics[width=0.82\linewidth]{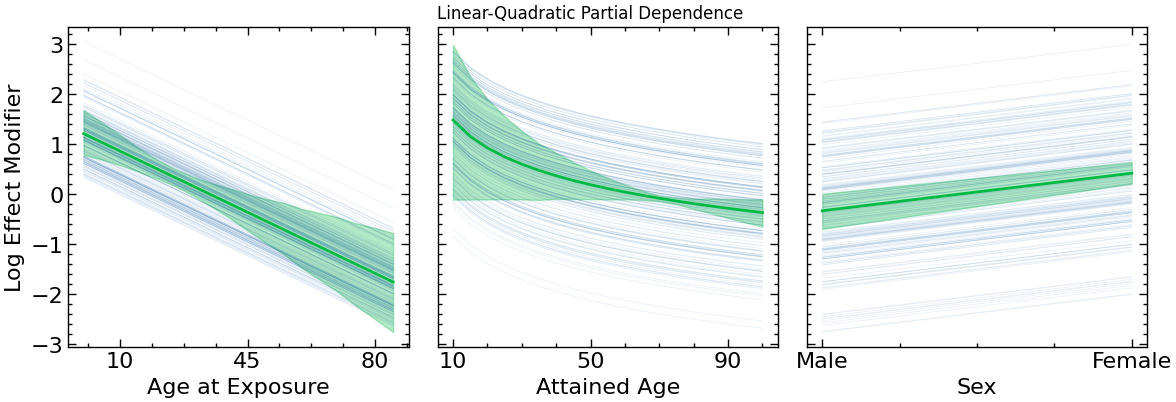}
    \includegraphics[width=0.82\linewidth]{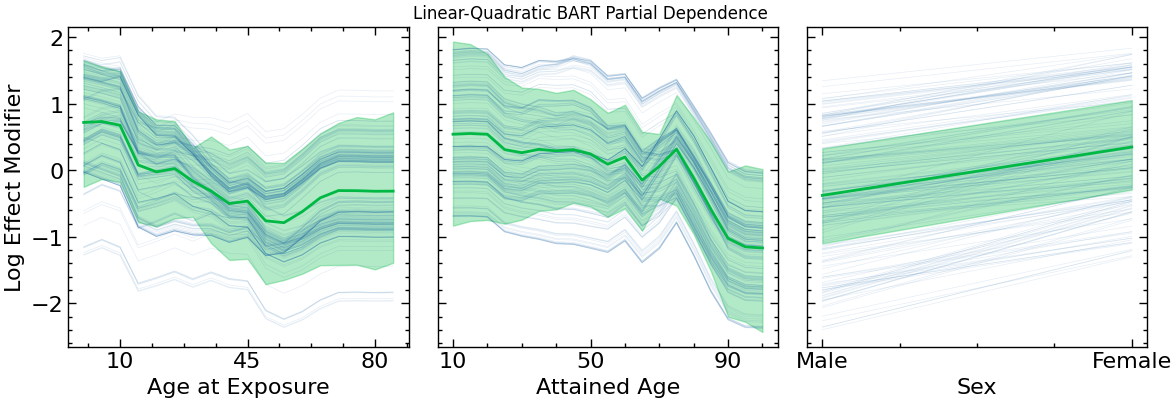}
    \caption{Partial dependence of the log effect modifier on age at exposure, attained age, and sex, for (from top to bottom) the linear model with parametric effect modifiers, the linear model with BART effect modifiers, the linear-quadratic model with parametric effect modifiers, and the linear-quadratic model with BART effect modifiers. Thin blue lines are individual conditional expectation curves (posterior means) for 200 rows of the data, 180 drawn at random and 20 drawn from rows with attained ages above 90 or ages at exposure above 80, so that the ends of the curves are covered. The green line is the partial dependence, the unweighted average of these curves, with its 95\% credible interval shaded. The log effect modifier is zero for the sex-averaged reference person exposed at age 30 at attained age 70.}
    \label{fig:partial-dependence}
\end{figure}

Figure~\ref{fig:partial-dependence} shows partial dependence and individual conditional expectation plots for the linear and linear-quadratic models with parametric and with BART effect modifiers. Each individual conditional expectation curve sets one covariate of a sampled row of the data to each value on the horizontal axis, and the partial dependence curve is the mean. Because the effect modifiers are anchored at the reference profile, all models' curves are on the same scale. Here we see the differences between the models that are most likely responsible for the improved predictive performance. The models with flexible BART effect modifiers and those with parametric effect modifiers agree that people exposed at a younger age tend to have higher excess relative risks, and they agree that, up to about age 50, the older one is at exposure, the lower the risk. Beyond age 50, however, they disagree: the BART models' log effect modifier stops decreasing and rises somewhat before leveling off, while the parametric models' continues to decrease linearly. The credible intervals of the BART models are wide at older ages at exposure, and age at exposure is strongly correlated with attained age, so this region of the partial dependence includes combinations of covariates, such as exposure at age 80 at an attained age of 20, that do not occur in the data.

The flexible models also disagree with the parametric models about how the excess relative risk changes with attained age. The parametric models predict that the excess relative risk \textit{gradually} declines with attained age, as the baseline cancer rate rises, while the flexible models suggest that it is fairly constant until the late seventies, after which it decreases sharply, indicating that people who have lived a long time have a much lower excess relative risk than the reference person exposed at age 30 at attained age 70. A declining excess relative risk does not imply a declining excess absolute risk, which can still rise with age as the baseline rate increases due to cancer from causes other than radiation exposure.

The added flexibility does not change the predicted effects of sex: the BART models predict nearly the same increased risk for females compared to males as the parametric models, and the individual conditional expectation curves for sex are nearly parallel, which suggests that BART found little interaction between sex and age.

\section{Conclusion}
We compare parametric and flexible tree-based Bayesian regression models and find that a linear dose-response model with a nonparametric component to capture effect heterogeneity among subpopulations performs best among the models considered on a 20-fold out-of-sample prediction task and according to the PSIS-LOO metric, although its advantage over a nonparametric dose-response model and the other linear and linear-quadratic models is small. These findings are consistent with the use of a linear dose-response model for radiation safety policy over the dose range where the data are informative, and showcase the ability of flexible, data-driven models to predict health outcomes for particular subpopulations. This modeling approach is applicable to a wide variety of prediction tasks where strong theory can guide a parametric portion of a model while leaving unknown or highly complex, interacting components to a flexible, data-driven model.

\section*{Acknowledgments}
This report makes use of data obtained from the Radiation Effects Research Foundation (RERF), Hiroshima and Nagasaki, Japan. RERF is a private, non-profit foundation funded by the Japanese Ministry of Health, Labour and Welfare and the U.S. Department of Energy, the latter through the National Academy of Sciences. The conclusions in this report are those of the authors and do not necessarily reflect the scientific judgment of RERF or its funding agencies.

\clearpage

\appendix
\section{Likelihood Derivation} \label{section:likelihood-derivation}
Standard Poisson regression uses the Poisson probability mass function as the likelihood function. The probability of observing $y$ cancer deaths given a Poisson mean of $\lambda$ deaths is
\begin{equation}
    P(Y = y) = \frac{\lambda^y}{y!}e^{-\lambda},
\end{equation}
where $y$ is fixed by the given data. Each stratum $i$ (a combination of city, sex, age at exposure category, and attained age category) contains $n_i$ rows of the grouped data, indexed by $j$, which differ in dose, calendar period, and the other covariates. We model the expected number of deaths in row $j$ of stratum $i$ as a function of the person-years, $p_{ij}$, the baseline risk of death per person-year, $\exp(\alpha_i)$, and the relative risk, $\phi_{ij}(\beta) = 1 + \text{ERR}(d_{ij}, s_{ij}, e_{ij}, a_{ij})$, where $\beta$ denotes all of the parameters of the relative risk model:
\begin{equation}
\lambda_{ij}(\alpha_i, \beta) = p_{ij} \exp(\alpha_i) \phi_{ij}(\beta).
\end{equation}

The likelihood of the relative risk and the baseline, given the observed deaths $y_{ij}$ and person-years, is therefore
\begin{equation}
    \ell_i(\alpha_i, \beta) = \prod_{j=1}^{n_i}
    \frac{(\phi_{ij}(\beta)\, e^{\alpha_i} p_{ij})^{y_{ij}}
          e^{-\phi_{ij}(\beta)\, e^{\alpha_i} p_{ij}}}{y_{ij}!}.
\end{equation}

Note that we assume each stratum of the population with similar characteristics has a fixed baseline cancer risk. Since we are only determining the relative risk, we can marginalize out the baseline risk under a flat prior on $\alpha_i$~\autocite{richardson_background_2012}:
\begin{equation}
    \ell_i(\beta) = \int_{-\infty}^\infty \ell_i(\alpha_i, \beta) \, \mathrm{d}\alpha_i,
\end{equation}
whose logarithm is
\begin{equation}
    \log\ell_i(\beta) = - Y_i \log S_i + \log\Gamma(Y_i) + \sum_{j=1}^{n_i} y_{ij} \bigl(\log\phi_{ij}(\beta) + \log p_{ij}\bigr) - \sum_{j=1}^{n_i} \log(y_{ij}!),
\end{equation}
where
\begin{equation}
    Y_i = \sum_{j=1}^{n_i} y_{ij},\qquad S_i = \sum_{j=1}^{n_i} \phi_{ij}(\beta)\, p_{ij}.
\end{equation}

The MCMC sampler uses a modified log-likelihood. First, we replace $\log\Gamma(Y_i)$ with $\log\Gamma(Y_i + 1) = \log Y_i!$. For strata with deaths, this adds the constant $\log Y_i$, which does not depend on the parameters. For strata with zero deaths, the contribution is zero.

Second, computing $S_i$ directly would require calculating $e^{w_{ij}}$, where $w_{ij} = \log p_{ij} + \log\phi_{ij}(\beta)$, an exponential that easily overflows. Instead, before exponentiating, we subtract from $w_{ij}$ its mean over the $n_i$ rows of the stratum:
\begin{equation}
    \tilde{w}_{ij} = w_{ij} - \bar{w}_i, \qquad
    \bar{w}_i = \frac{1}{n_i} \sum_{j=1}^{n_i} w_{ij}, \qquad
    \tilde{S}_i = \sum_{j=1}^{n_i} e^{\tilde{w}_{ij}} = S_i e^{-\bar{w}_i}.
\end{equation}
The shift does not change the log-likelihood. The shifted values $\tilde{w}_{ij}$ appear in two of its terms, and the two changes cancel:
\begin{align}
    \sum_{j=1}^{n_i} y_{ij}\tilde{w}_{ij}
        &= \sum_{j=1}^{n_i} y_{ij} w_{ij} - Y_i \bar{w}_i, \\
    -Y_i \log\tilde{S}_i
        &= -Y_i \log S_i + Y_i \bar{w}_i .
\end{align}

The sampler uses $\sum_i \log\ell_i(\beta)$, where for each stratum
\begin{equation}
    \log\ell_i(\beta) = \sum_{j=1}^{n_i} y_{ij}\tilde{w}_{ij}
    - \sum_{j=1}^{n_i} \log(y_{ij}!)
    - Y_i \log\tilde{S}_i + \log\Gamma(Y_i + 1).
\end{equation}

\clearpage

\printbibliography

\end{document}